\documentclass[aps,prd,superscriptaddress,nofootinbib,10pt]{revtex4-2}
\usepackage{amsmath,amssymb}
\usepackage[english]{babel}
\usepackage[utf8]{inputenc}
\usepackage{latexsym}
\usepackage{color}
\def\DR{\rm I\kern-1.45pt\rm R}
\def\DC{\kern2pt {\hbox{\sqi I}}\kern-4.2pt\rm C}

\newcommand{\ba}{\begin{array}}
\newcommand{\ea}{\end{array}}
\newcommand{\be}{\begin{equation}}
\newcommand{\ee}{\end{equation}}
\newcommand{\bea}{\begin{eqnarray}}
\newcommand{\eea}{\end{eqnarray}}

\begin{document}
\title{From the $\mathbb{CP}^2$-Rosochatius system to the generalized MICZ-Kepler system on the (pseudo)sphere}
\author{Erik Khastyan}
\email{erik.khastyan@yerphi.am}
\affiliation{Yerevan Physics Institute, 2 Alikhanian Brothers St., Yerevan  0036, Armenia}
\author{Levon Mardoyan}
\email{mardoyan@ysu.am}
\affiliation{Bogoliubov Laboratory of Theoretical Physics, Joint Institute for Nuclear Research, 141980, Dubna,   Russia}
\affiliation{Yerevan State University, 1 Alex Manoogian St., Yerevan, 0025, Armenia}
\author{Armen Nersessian}
\email{arnerses@yerphi.am}
\affiliation{Yerevan Physics Institute, 2 Alikhanian Brothers St., Yerevan  0036, Armenia}
\affiliation{Bogoliubov Laboratory of Theoretical Physics, Joint Institute for Nuclear Research, 141980, Dubna,   Russia}
\affiliation{Institute of Radiophysics and Electronics, Ashtarak-2, 0203, Armenia }
\author{Hovhannes Shmavonyan}
\email{hovhannes.shmavonyan@aanl.am}
\affiliation{Yerevan Physics Institute, 2 Alikhanian Brothers St., Yerevan  0036, Armenia}
\begin{abstract}
We perform the Kustaanheimo-Stiefel transformation of the $\mathbb{CP}^2$-Rosochatius system and show that it yields the generalized MICZ-Kepler problem on a three-dimensional hyperboloid. By reducing the constants of motion of the $\mathbb{CP}^2$-Rosochatius system, we obtain the integrals of the generalized MICZ-Kepler problem on the hyperboloid and their symmetry algebra. We observe that the constant magnetic field in the initial system has no qualitative effect on the resulting system.
Finally, we perform an analytic continuation that yields the generalized MICZ-Kepler problem on a three-dimensional sphere. We obtain its constants of motion and their symmetry algebra.
\end{abstract}

\maketitle

\section{Introduction}

An $N$-dimensional mechanical system is called {\sl integrable} if it possesses $N$ mutually commuting, functionally independent constants of motion. If it possesses additional functionally independent constants of motion, it is called {\sl superintegrable}. In particular, an $N$-dimensional mechanical system with $2N-1$ functionally independent constants of motion is called {\sl maximally superintegrable}.
The textbook examples of maximally superintegrable systems are the $N$-dimensional oscillator and Coulomb systems. 
 These systems admit numerous generalizations that preserve their maximal superintegrability.
The simplest superintegrable deformations of the $N$-dimensional oscillator and Coulomb systems can be constructed by adding the potential
\be
\delta V=\sum_{i=1}^N\frac{g_i^2}{2x_i^2}
\ee
where $x_i$ are the Cartesian coordinates of $N$-dimensional Euclidean space.
This was first noticed by Smorodinsky and Winternitz, who subsequently investigated the superintegrability of these systems in detail \cite{sw1}. For this reason, these models are called systems of the Smorodinsky-Winternitz type. Despite their simplicity, these systems possess a rich symmetry structure and have attracted considerable interest in mathematical and theoretical physics. Numerous studies have been devoted to their properties and further generalizations. In addition to the aforementioned publications, we refer the reader to Refs.~\cite{Evans}.
Note also that the Smorodinsky-Winternitz deformations of the oscillator and Coulomb systems are the simplest cases of the generalized Calogero model with an oscillator potential associated with an arbitrary Coxeter root system \cite{cal} and of the less widely known Calogero-Coulomb system \cite{ccHN}.
Thus, observations made in these simple models may also be relevant to the more general Calogero models.

Both the oscillator and the Coulomb systems admit superintegrable generalizations to spheres and hyperboloids \cite{higgs}. The Smorodinsky-Winternitz deformations of these systems admit similar generalizations,
which have been  studied by many authors from different perspectives, including its rediscovery as a superintegrable spherical generalization of the Smorodinsky-Winternitz system \cite{mack}. Superintegrable generalizations of the Calogero model to the sphere also exist \cite{CalogeroSph1}.
Moreover, a spherical generalization of the Smorodinsky-Winternitz oscillator was first proposed by Rosochatius in the nineteenth century, although its superintegrability was not recognized at the time \cite{rosochatius}.



It has long been known that the energy surfaces of two-, three-, and five-dimensional Coulomb systems can be related to those of two-, four-, and eight-dimensional oscillators by the Levi-Civita-Bohlin, Kustaanheimo-Stiefel, and Hurwitz transformations, respectively \cite{Bohl}. More generally, reduction of two-, four-, and eight-dimensional oscillator-like models by the action of the groups $\mathbb{Z}_2$, $U(1)$, and $SU(2)$, respectively, yields two-, three-, and five-dimensional Coulomb-like systems characterized by the presence of the corresponding ($\mathbb{Z}_2$/Dirac/Yang) monopoles \cite{hopf}.
  Notice that the three-dimensional Coulomb-like system  with a Dirac monopole, was independently introduced by Zwanziger and by McIntosh and Cisneros\cite{MICZ},  is usually reffered to as the MICZ-Kepler system.  The same transformations relate oscillator and (MICZ-)Kepler systems on spheres and hyperboloids, albeit in a slightly asymmetric manner: oscillator systems on both the sphere and the hyperboloid yield, upon the corresponding reductions, MICZ-Kepler-like systems on the hyperboloid \cite{np}. To obtain a MICZ-Kepler-like system on the sphere, one can perform an appropriate analytic continuation.

Both the oscillator and the Smorodinsky-Winternitz oscillator admit non-maximally superintegrable generalizations to complex projective spaces $\mathbb{CP}^N$ specified by the coupling   to a constant magnetic field \cite{CPosc,INS} (to our knowledge, analogous generalizations of the Kepler-Coulomb problem are not known).  
We will refer to them as {  \sl $\mathbb{CP}^N$-oscillator} and the { \sl $\mathbb{CP}^N$-Rosochatius system}, respectively. 
%
%
The Kustaanheimo-Stiefel transformation of the $\mathbb{CP}^2$-oscillator yields the MICZ-Kepler system on the hyperboloid \cite{conifold}, as does the corresponding transformation of the oscillator on the four-dimensional sphere. However, the Kustaanheimo-Stiefel transformation of the $\mathbb{CP}^2$-Rosochatius system has not yet been considered.
On the other hand,  in  the flat limit   $R_0\to \infty$, this system reduces to the $\mathbb{C}^N$-Smorodinsky-Winternitz oscillator \cite{shmavon}.
The Kustaanheimo-Stiefel transformation of the $\mathbb{C}^2$-Smorodinsky-Winternitz oscillator yields the so-called generalized MICZ-Kepler system discussed in Ref.~\cite{mardoyan0}. Thus, one may expect the Kustaanheimo-Stiefel transformation of the $\mathbb{CP}^2$-Rosochatius system to yield the generalized MICZ-Kepler system on the hyperboloid introduced in Ref.~\cite{mnMICZ}. In this paper, we show that this is indeed the case. Furthermore, we obtain explicit expressions for its symmetry generators and their symmetry algebra. We then perform an analytic continuation to obtain the generalized MICZ-Kepler system on the sphere \cite{mnMICZ}  and its symmetry algebra. 
\\

The paper is organized as follows.

In {\sl Section 2}, we briefly review the $\mathbb{C}^N$-Smorodinsky-Winternitz oscillator and perform the Kustaanheimo-Stiefel transformation of the $\mathbb{C}^2$ system to the generalized MICZ-Kepler problem.

In {\sl Section 3}, we present the $\mathbb{CP}^N$-Rosochatius system and perform the Kustaanheimo-Stiefel transformation of the $\mathbb{CP}^2$-Rosochatius system to the generalized MICZ-Kepler system on a three-dimensional hyperboloid. We construct the constants of motion of the latter system and its symmetry algebra.

In {\sl Section 4}, we perform an analytic continuation of the generalized MICZ-Kepler system on a three-dimensional hyperboloid, yielding its spherical counterpart.

In {\sl Section 5}, we summarize our results and discuss possible future developments.
\section{Kustaanheimo-Stiefel transformation of the $\mathbb{C}^2$-Smorodinsky-Winternitz oscillator \cite{shmavon}}

In this section, we present the main properties of the $\mathbb{C}^N$-Smorodinsky-Winternitz oscillator and then perform, for $N=2$, its Kustaanheimo-Stiefel transformation to the generalized MICZ-Kepler system.
 \\

The $\mathbb{C}^N$-Smorodinsky-Winternitz oscillator is defined by the Hamiltonian
\be\label{Hamplan}
\mathcal{H}=\sum_{a}I_a,\qquad I_{a}=\pi_a\bar{\pi}_a+\frac{g_a^2}{z^a\bar{z}^a}+\omega^{2}z^a\bar{z}^a\;,
\ee
where $z^a, \pi_a$ are complex (phase space) variables with the following nonzero Poisson bracket relations:
\be
\{\pi_a,z^b\}=\delta_{ab},\qquad \{\bar{\pi}_a,\bar{z}^b\}=\delta_{ab}, \quad \{{\pi}_a,\bar{\pi}_b\}=\imath B \delta_{ab}.
\ee
This system can be interpreted as a sum of $N$ two-dimensional singular oscillators interacting with a constant magnetic field perpendicular to their respective planes. In addition to the $N$ commuting constants of motion $I_a$, it possesses another set of $N$ constants of motion associated with the manifest $(U(1))^N$ symmetries and a further set of constants of motion defined in analogy with those of the conventional Smorodinsky-Winternitz oscillator:
\be
L_{a\bar{a}}=\imath(\pi_a z^a-\bar{\pi}_a\bar{z}^a)-{B}z^a{\bar z}^a\;, \quad I_{ab}=L_{a\bar b}L_{b\bar a}+\Big(\frac{g_a^2z^b\bar{z}^b}{z^a\bar{z}^a}+\frac{g_b^2z^a\bar{z}^a}{z^b\bar{z}^b}\Big), \; \qquad
\{L_{a\bar a}, \mathcal{H}\}=\{I_{ab},\mathcal{H}\}=0,
\ee
where $L_{a\bar b}$ are the generators of the $U(N)$ algebra:
\be\label{SUN}
L_{a\bar b}=\imath(\pi_az^b-\bar{\pi}_b\bar{z}^a)-{B}\bar{z}^a z^b\;:\quad \
\{L_{a\bar b},L_{c\bar d}\}
=i\delta_{ad}L_{c\bar b}
-i\delta_{cb}L_{a\bar d}
\ee
The symmetry generators $I_{ab}$ and $I_a$ commute with $L_{a\bar a}$ owing to the manifest $U(1)^N$ symmetry:
\be
\{L_{a\bar a}, I_b\}=\{L_{a\bar a}, I_{bc}\}= \{L_{a\bar a}, L_{b\bar b}\}=\{I_{a}, I_b\}=0.
\ee
The remaining Poisson brackets between them are given by
\be
\{I_{a},I_{bc}\}= \delta_{ab}S_{ac}+\delta_{ac}S_{ab},\qquad \{I_{ab},I_{cd}\}=\delta_{bc}T_{abd}+\delta_{ac}T_{bcd}-\delta_{bd}T_{acd}-\delta_{ad}T_{abc} ,
\ee
where
\begin{equation}
\label{eq:Sab_complete}
\begin{aligned}
S_{ab}^2 &= 4I_{ab}I_aI_b- (L_{a\bar a}I_b + L_{b\bar b}I_a)^2 - 4g_a^2I_b^2 - 4g_b^2I_a^2 - 4\omega^2 I_{ab}(I_{ab} - L_{a\bar a}L_{b\bar b}) + 4\omega^2 g_b^2 L_{a\bar a}^2 + 4\omega^2 g_a^2 L_{b\bar b}^2 + 16g_a^2g_b^2\omega^2 \\
&- 2B(I_{ab} - L_{a\bar a}L_{b\bar b})(L_{a\bar a}I_b + L_{b\bar b}I_a) - B^2(I_{ab} - L_{a\bar a}L_{b\bar b})^2 + 4B(g_b^2 I_a L_{a\bar a} + g_a^2 I_b L_{b\bar b}) + 4B^2 g_a^2 g_b^2,
\end{aligned}
\end{equation}
and
\begin{equation}\label{eq:Tabc_complete}
\begin{aligned}
T_{abc}^2& = 2(I_{ab}-L_{a\bar a}L_{b\bar b})(I_{bc}-L_{b\bar b}L_{c\bar c})(I_{ac}-L_{a\bar a}L_{c\bar c})
+ 2I_{ab}I_{ac}I_{bc} + L_{a\bar a}^2 L_{b\bar b}^2 L_{c\bar c}^2 - (I_{bc}^2 L_{a\bar a}^2 + I_{ab}^2 L_{c\bar c}^2 + I_{ac}^2 L_{b\bar b}^2) \\
- 4&\big(g_c^2 I_{ab}(I_{ab} - L_{a\bar a}L_{b\bar b}) + g_a^2 I_{bc}(I_{bc} - L_{b\bar b}L_{c\bar c}) + g_b^2 I_{ac}(I_{ac} - L_{a\bar a}L_{c\bar c})\big) \\
+ 4&g_b^2 g_c^2 L_{a\bar a}^2 + 4g_a^2 g_c^2 L_{b\bar b}^2 + 4g_a^2 g_b^2 L_{c\bar c}^2 + 16g_a^2 g_b^2 g_c^2.
\end{aligned}
\end{equation}
To express the symmetry algebra in a simpler form, we redefine the generators:
\be
M_{aa}=L_{a\bar a}^2+4g_a^2,\quad
M_{ab}=I_{ab}-\frac{1}{2}L_{a\bar a}L_{b\bar b}
\quad (a\neq b),\quad
M_{a0}=I_a-\frac{B}{2}L_{a\bar a},\quad
M_{00}=4\omega^2+B^2.
\ee
In terms of these generators, the symmetry algebra reads
\be
\{M_{ab},M_{cd}\}=\delta_{bc}T_{abd}+\delta_{ac}T_{bcd}-\delta_{bd}T_{acd}-\delta_{ad}T_{abc} ,\quad  \{M_{a0},M_{bc}\}=\delta_{ab}S_{ac}+\delta_{ac}S_{ab},
\ee
where
\be
\begin{aligned}
S_{ab}^2&=4M_{ab}M_{a0}M_{b0}+\Big(\omega^2+\frac{B^2}{4}\Big)(M_{aa}M_{bb}-4M_{ab}^2)-M_{b0}^2 M_{aa}-M_{a0}^2 M_{bb},\\
T_{abc}^2&=4M_{ab}M_{bc}M_{ac}-M_{ab}^2M_{cc}-M_{ac}^2M_{bb}-M_{bc}^2M_{aa}+\frac{1}{4}M_{aa}M_{bb}M_{cc}.
\end{aligned}
\ee
The tensor $T_{abc}$ is totally antisymmetric.
In the above expression for $T_{abc}^2$, we assume that
$a$, $b$, and $c$ are pairwise distinct.

Equivalently,
\be
\{M_{AB},M_{CD}\}=\hat \delta_{BC}R_{ABD}+\hat \delta_{AC}R_{BCD}-\hat \delta_{BD}R_{ACD}-\hat \delta_{AD}R_{ABC},\qquad {\rm where }\quad \hat\delta_{AB}
=\delta_{AB}-\delta_{A0}\delta_{B0},
\ee
with $R_{abc}=T_{abc}$ and $R_{0ab}=S_{ab}$,
and
\be
R_{ABC}^2=4M_{AB}M_{BC}M_{AC}-M_{AB}^2M_{CC}-M_{AC}^2M_{BB}-M_{BC}^2M_{AA}+\frac{1}{4}M_{AA}M_{BB}M_{CC}.
\ee
The capital indices run from $0$ to $N$, and $R_{ABC}$ and $M_{AB}$ are antisymmetric and symmetric, respectively. For $R_{ABC}$ in the above expression, we assume that
$A$, $B$, and $C$ are pairwise distinct.
\subsection*{Kustaanheimo-Stiefel transformation  }

Let us reduce the $\mathbb{C}^2$-Smorodinsky-Winternitz system by the $U(1)$ group action generated by
\be
J_0 = L_{11} + L_{22} = \imath (z\pi - \bar{z} \bar{\pi}) - B z \bar{z}.
\ee
For this purpose, we choose six independent functions of the initial phase space variables that commute with this generator:
\be
q_k = z \sigma_k \bar{z}, \qquad p_k = \frac{z \sigma_k \pi + \bar{\pi} \sigma_k \bar{z}}{2 z \bar{z}}, \qquad k=1,2,3,
\ee
where $\sigma_k$ are the standard $2 \times 2$ Pauli matrices (matrix indices are suppressed).   We then calculate their Poisson brackets and fix the value of the $U(1)$ generator $J_0 = 2s$. As a result, we obtain the reduced Poisson brackets
\be
\{q_k, q_l\} = 0, \quad \{p_k, q_l\} = \delta_{kl}, \quad \{p_k, p_l\} = s \, \epsilon_{klm} \frac{q_m}{q^3}, \qquad q:= |\mathbf{q}|=\sqrt{\sum_{k=1}^3 q_kq_k}
\ee
Expressing the Hamiltonian in terms of $q_i$, $p_i$, $J_0$ and fixing the value of the latter, we obtain
\be
H_{SW} = 2q \left[ \frac{\mathbf{p}^2}{2} + \frac{s^2}{2q^2} + \frac{Bs}{2q} + \frac{1}{2}\left(\frac{B^2}{4} + \omega^2\right) + \frac{g_1^2}{q(q+q_3)} + \frac{g_2^2}{q(q-q_3)} \right].
\ee
Thus, we have reduced the $\mathbb{C}^2$-Smorodinsky-Winternitz oscillator to a three-dimensional system. To obtain a Coulomb-like system, we fix the energy surface $H_{SW} - E_{SW} = 0$ and divide by $2q$. This yields the equation
\be
{\cal H}_{gMICZ} - \mathcal{E} = 0, \qquad \text{with} \quad \mathcal{E} \equiv -\frac{\omega^2 + B^2/4}{2},
\ee
and
\be
{\cal H}_{gMICZ} = \frac{\mathbf{p}^2}{2} + \frac{s^2}{2q^2} + \frac{g_1^2}{q(q+q_3)} + \frac{g_2^2}{q(q-q_3)} - \frac{\gamma}{q}, \qquad \text{with} \quad \gamma \equiv \frac{E_{SW} - Bs}{2}.
\ee
The latter expression defines the Hamiltonian of the generalized MICZ-Kepler problem \cite{mardoyan0}. We have thus transformed the energy surface of the reduced $\mathbb{C}^2$-Smorodinsky-Winternitz oscillator into that of the generalized MICZ-Kepler system.

{\sl The reduced system contains only the interaction with a Dirac monopole field. The constant magnetic field of the original system does not appear explicitly in the reduced system: its effect is absorbed into the fixed parameters $s$ and $\gamma$.}

We now apply this reduction to the constants of motion. Before doing so, it is convenient to express the $u(2)$ generators \eqref{SUN} in the form
\be
J_{0}=i(z\pi-\bar z \bar \pi)-{Bz\bar z}, \quad J_k=\frac{i}{2}
\left(\bar\pi\sigma_k\bar z-z\sigma_k\pi\right)+\frac{Bz\sigma_k\bar z}{2}\; :\{J_0, J_i\}=0,\quad \{J_i,J_j\}=\varepsilon_{ijk}J_k.
\ee
After reduction, we have $J_0 = 2s$. The remaining $su(2)$ generators become the generators of $so(3)$ rotations in three-dimensional Euclidean space in the presence of a Dirac monopole at the origin:
\be
J_k = \epsilon_{klm} p_l q_m - s \frac{q_k}{q}.
\ee
The symmetry generators for the generalized MICZ-Kepler system can then be written as
\be
\begin{aligned}
&{\cal I} = \frac{I_1-I_2}{2} + \frac{B}{4}(L_{22}-L_{11}) = p_1 J_2 - p_2 J_1 + \gamma \frac{q_3}{q} + \frac{g_1^2(q-q_3)}{q(q+q_3)} - \frac{g_2^2(q+q_3)}{q(q-q_3)},
 \\
 &
{\cal L} = \frac{1}{2}(L_{22}-L_{11}) = J_3 = p_1 q_2 - q_1 p_2 - s\frac{ q_3}{q},\qquad
{\cal J} = I_{12} = J_1^2 + J_2^2 + \frac{g_1^2(q-q_3)}{q+q_3} + \frac{g_2^2(q+q_3)}{q-q_3}.
\end{aligned}
\ee
Note that ${\cal I}$ is a generalization of the $z$-component of the Runge-Lenz vector.

The relation between the initial and reduced systems allows us to obtain the symmetry algebra of the latter from that of the $\mathbb{C}^2$-Smorodinsky-Winternitz system.
Namely,  
\be
\{{\cal L},{\cal J}\} = \{{\cal L},{\cal I}\} = 0,\quad
\{{\cal I},{\cal J}\} = S,
\ee
where $S$ coincides with $S_{12}$ of the $\mathbb{C}^{2}$-Smorodinsky-Winternitz system and can be written using the generators of the reduced system,
\begin{equation}
\begin{aligned}
S^2 = 2{\cal H}_{gMICZ} &\left[4\Big({\cal J}+\frac{1}{2}\big({\cal L}^2-s^2\big)\Big)^2 - \Big(4g_2^2+({\cal L}+s)^2\Big)\Big(4g_1^2+({\cal L}-s)^2\Big)\right]- \Big(4g_2^2+({\cal L}+s)^2\Big)\big({\cal I}+\gamma\big)^2  \\
& - \Big(4g_1^2+({\cal L}-s)^2\Big)\big({\cal I}-\gamma\big)^2
- 4\Big({\cal J}+\frac{1}{2}({\cal L}^2-s^2)\Big)\big({\cal I}-\gamma\big)\big({\cal I}+\gamma\big).
\end{aligned}
\label{eq:S_algebra}
\end{equation}
A crucial observation is that, although the initial system interacts with a magnetic field, neither the reduced symplectic structure nor the generators of the reduced symmetry algebra depend explicitly on $B$. Thus, at fixed reduced parameters, the system retains no explicit dependence on the original magnetic field.

\section{Kustaanheimo-Stiefel transformation of the $\mathbb{CP}^2$-Rosochatius system}
In this section, we perform the Kustaanheimo-Stiefel transformation of the $\mathbb{CP}^2$-Rosochatius system to the generalized MICZ-Kepler system on a three-dimensional hyperboloid.

The configuration space of the $\mathbb{CP}^N$-Rosochatius system is the $N$-dimensional complex projective space equipped with the $SU(N+1)$-invariant Ka\"hler structure defined by the Fubini-Study metric
 \begin{equation}
 \sum_{a, b=1}^N g_{a\bar b}dz^ad{\bar z}^b =R^2_0\sum_{a, b=1}^N\frac{\partial^2\log(1+z\bar z)}{\partial z^a\partial\bar z^b}dz^ad{\bar z}^b =
R^2_0 \sum_{a, b=1}^N \left(\frac{\delta_{ a \bar b}}{1+z \bar z}-\frac{\bar z^az^b}{(1+z \bar z)^2 }\right)dz^ad\bar z^b.
 \label{FS-section3} \end{equation}

%
The $\mathbb{CP}^N$-Rosochatius system is defined by the
 symplectic structure
\be
\Omega=\sum_{a=1}^N
(dz^a\wedge d\pi_a +d{\bar z}^{a}\wedge d{\bar\pi}_a) + B\sum_{a,b=1}^N\imath g_{a\bar b}dz^a\wedge
d{\bar z}^b,
\label{hn}\ee
  and the Hamiltonian
\be\label{Ham}
{\cal H}_{Ros}=\sum_{a,b=1}^N {g^{\bar a b}\bar\pi_a\pi_b} + R^2_0(1+z\bar z)\left(\omega_0^2+ \sum_{a=1}^N\frac{ \omega_a^2}{z^a{\bar z}^a}\right)-R^2_0\sum_{i=0}^N\omega^2_i,
\ee
where $g_{a\bar b}$ is defined in \eqref{FS-section3} and $g^{\bar a b}=R_{0}^{-2}(1+z\bar z)(\delta^{\bar a b}+ \bar z^a z^b)$ is its inverse.
The corresponding Poisson brackets are specified by the following nonzero relations:
 \be \label{com1}
\{\pi_a, z^b\}=\delta_a^b,\quad \{\bar\pi_a, \bar z^b\}=\delta_{\bar a}^{\bar b},\quad \{\pi_a,\bar\pi_b\}=\imath B{R^2_0}\left(\frac{\delta_{a\bar b}}{1+z\bar z}-\frac{\bar z^a z^b}{(1+z\bar z)^2}\right).
\ee
The last term in the symplectic structure \eqref{hn} describes the interaction with a constant magnetic field of magnitude $B$.

The $su(N+1)$ generators are given by
\bea\label{suN1}
&J_{a\bar b}=\imath(z^b\pi_a-\bar\pi_b\bar z^a)- B\frac{R^2_0\bar z^a z^b}{1+z\bar z},\quad
J_{a}=\pi_a+\bar z^a(\bar z\bar\pi)+\imath B\frac{R^2_0{\bar z}^a}{1+z\bar z}
:&
\label{su}\\
&\{J_{a\bar b}, J_{c\bar d}\}=
\imath\delta_{a\bar d}J_{c\bar b}
-\imath\delta_{c\bar b}J_{a\bar d},\quad \{J_{a}, {\bar J}_{b}\}=-\imath (J_{a\bar b}-\mathcal{J}_0 \delta_{a\bar b}),\quad \{J_a, { J}_{b\bar c}\}=\imath J_b\delta_{a\bar c},&
\eea
where
\be
\mathcal{ J}_0\equiv -\sum_{a=1}^N J_{a\bar a}-BR^2_0  =-\imath (z\pi-\bar z\bar\pi)
- \frac{BR^2_0 }{1+z\bar z}.
\label{J0}\ee
The model has $N$ manifest (kinematical) $U(1)$ symmetries with generators
\be
\mathcal{ J}_a :=J_{a\bar a}=\imath\pi_a z^a-\imath\bar{\pi}_a\bar{z}^a-B\frac{R^2_0 z^a{\bar z}^a}{1+z{\bar z}}\; :\quad\{J_{a\bar a}, \mathcal{H}\}=0,
\label{u1n}\ee
and hidden symmetries with second-order generators $I_{AB}=(I_{0a},I_{ab})$ defined as
\be
I_{0a}=\frac{J_{a}{\bar J}_{a}}{R^2_0} +R^2_0\omega_0^2 z^a{\bar z}^a +\frac{R^2_0\omega_a^2}{{\bar z}^a z^a} ,\qquad I_{ab}=\frac{J_{a\bar b}J_{b\bar a}}{R^2_0}+R^2_0\omega_a^2\frac{z^b{\bar z}^b}{z^a{\bar z}^a} +
R^2_0\omega_b^2\frac{z^a{\bar z}^a}{z^b{\bar z}^b}\; :  \quad\{I_{AB}, \mathcal{H}\}=0.
\label{fradkinRos}\ee

The relevant symmetry algebra is given by the brackets
\be
\{\mathcal J_{A}, I_{BC}\}=0, \qquad \{I_{AB}, I_{CD}\}=\delta_{BC}T_{ABD}+\delta_{AC}T_{BCD}-\delta_{BD}T_{ACD}-\delta_{AD}T_{ABC},
\ee
with
\be
\begin{aligned}
T_{ABC}^{2}&
=\frac{1}{R_0^{8}}\Bigg\{
2\left(R_0^{2}I_{AB}-\mathcal J_A\mathcal J_B\right)
 \left(R_0^{2}I_{BC}-\mathcal J_B\mathcal J_C\right)
 \left(R_0^{2}I_{AC}-\mathcal J_A\mathcal J_C\right)
+2R_0^{6}I_{AB}I_{AC}I_{BC}\\
& +\mathcal J_A^{2}\mathcal J_B^{2}\mathcal J_C^{2}-R_0^{4}I_{BC}^{2}\mathcal J_A^{2}-R_0^{4}I_{AB}^{2}\mathcal J_C^{2}-R_0^{4}I_{AC}^{2}\mathcal J_B^{2}\\
& -4 R_0^{6}\Big[
\omega_C^{2}I_{AB}
    \left(R_0^{2}I_{AB}-\mathcal J_A\mathcal J_B\right)
+ \omega_A^{2}I_{BC}
    \left(R_0^{2}I_{BC}-\mathcal J_B\mathcal J_C\right)
+ \omega_B^{2}I_{AC}
    \left(R_0^{2}I_{AC}-\mathcal J_A\mathcal J_C\right)
\Big]
\\
&
+4R_0^{8}\Big[\omega_B^{2}\omega_C^{2}\mathcal J_A^{2}
+ \omega_A^{2}\omega_C^{2}\mathcal J_B^{2}
+ \omega_A^{2}\omega_B^{2}\mathcal J_C^{2}
+4R_0^{4}\omega_A^{2}\omega_B^{2}\omega_C^{2}\Big]
\Bigg\},\qquad {\rm where}\quad I_{00} := \frac{\mathcal J_0^2}{R_0^2}+2R_0^2\omega_0^2
\end{aligned}
\ee
The Hamiltonian is expressed in terms of these generators as follows:
\be
\mathcal{H}
 = \frac12\sum_{A,B=0}^{N} I_{AB}  - R_0^2\sum_{A=0}^{N}\omega_A^2   - \frac{B^2R_0^2}{2}
 = \sum_{a=1}^{N} I_{0a}
    + \frac12\sum_{a,b=1}^{N} I_{ab}
    - R_0^2\sum_{a=1}^{N}\omega_a^2
    + \frac{\mathcal{J}_0^{\,2}-B^2R_0^4}{2R_0^2}.
\label{HI}\ee
With these expressions at hand, we are ready to perform the Kustaanheimo-Stiefel transformation of the $\mathbb{CP}^2$-Rosochatius system.
\subsection*{Kustaanheimo--Stiefel transformation}
To perform the Kustaanheimo-Stiefel transformation of the $\mathbb{CP}^2$-Rosochatius system, we first reduce the system by the $U(1)$ group action generated by \eqref{J0}. We then transform the fixed-energy surface of the reduced Hamiltonian into that of a three-dimensional Coulomb-like system.

The $\mathbb{CP}^2$-Rosochatius system possesses the following functionally independent constants of motion:
$ \mathcal{J}_{1},\mathcal{J}_{2}, I_{01},I_{02},I_{12}$, defined by\ \eqref{u1n},\eqref{fradkinRos}.
Since they are related to the Hamiltonian through \eqref{HI}, the system has four constants of motion independent of the Hamiltonian. For convenience, we combine them into $\mathcal{J}_0 = -\mathcal{J}_{1}-\mathcal{J}_{2}-BR^2_0$ (cf.~\eqref{J0}) and
\be
 \mathcal{L} =\frac12\left( \mathcal{J}_{2} -\mathcal{ J}_{1}\right) ,\qquad \mathcal{K}=R_0^2 I_{12}+\mathcal{L}^2+R_0^4(\omega_1^2+\omega_2^2),\qquad
\mathcal{A}=I_{01}-I_{02}
+\frac{3\mathcal{J}_0+BR_0^2}{2R_0^2}\mathcal{L}
+R_0^2(\omega_1^2-\omega_2^2).\label{Rcm2}
\ee
Consequently, all of them descend to the six-dimensional reduced phase
space.
Their only nonzero mutual Poisson bracket is
$\{\mathcal{A},\mathcal{K}\}=\mathcal{S}=2R_0^2T_{012}$, so that
$\mathcal{S}^2=4R_0^4T_{012}^2$. The polynomial closure is
\be
\begin{split}
\frac{R_0^4}{4}\mathcal{S}^2&={}
\Bigl[\mathcal{K}-\mathcal{L}^2-\tfrac14(\mathcal{J}_0+BR_0^2)^2
      -2R_0^4(\omega_1^2+\omega_2^2)\Bigr]\cdot\Bigl[R_0^2\mathcal{H}-\mathcal{K}
      +R_0^4(\omega_1^2+\omega_2^2)
      +\tfrac14(B^2R_0^4-\mathcal{J}_0^2)\Bigr]^2\\
&-\mathcal{K}\Bigl[R_0^2\mathcal{A}-\tfrac12(\mathcal{J}_0+BR_0^2)\mathcal{L}
      -R_0^4(\omega_1^2-\omega_2^2)\Bigr]^2\\
&+\Bigl[2R_0^4(\omega_1^2-\omega_2^2)+(\mathcal{J}_0+BR_0^2)\mathcal{L}\Bigr]\cdot\Bigl[R_0^2\mathcal{A}-\tfrac12(\mathcal{J}_0+BR_0^2)\mathcal{L}
      -R_0^4(\omega_1^2-\omega_2^2)\Bigr]\\      
&\cdot\Bigl[R_0^2\mathcal{H}-\mathcal{K}
      +R_0^4(\omega_1^2+\omega_2^2)
      +\tfrac14(B^2R_0^4-\mathcal{J}_0^2)\Bigr]\\
&+(\mathcal{J}_0^2+4R_0^4\omega_0^2)
\Biggl\{-\Bigl[\mathcal{K}-\mathcal{L}^2-R_0^4(\omega_1^2+\omega_2^2)\Bigr]
\cdot\Bigl[\mathcal{K}-R_0^4(\omega_1^2+\omega_2^2)
                -\tfrac14(\mathcal{J}_0+BR_0^2)^2\Bigr]\\
&\qquad+R_0^4\omega_1^2\Bigl(\mathcal{L}-\tfrac12(\mathcal{J}_0+BR_0^2)\Bigr)^2
       +R_0^4\omega_2^2\Bigl(\mathcal{L}+\tfrac12(\mathcal{J}_0+BR_0^2)\Bigr)^2+4R_0^8\omega_1^2\omega_2^2\Biggr\}.
\end{split}
\label{cp2int}
\ee
Let us reduce this system by the $U(1)$ action generated by \eqref{J0}.
For this purpose, we introduce the six $U(1)$-invariant functions
\begin{equation}
 Q_k=z\sigma_k\bar z,
 \qquad
 P_k=\frac{z\sigma_k\pi+\bar\pi\sigma_k\bar z}{2z\bar z},
 \qquad
 \{Q_k,\mathcal{J}_0\}=\{P_k,\mathcal{J}_0\}=0,
 \qquad k=1,2,3,
 \label{eq:KS-variables}
\end{equation}
where $\sigma_k$ are the standard $2\times2$ Pauli matrices.   The Pauli-matrix identity gives
 $\sum_{k=1}^{3}Q_k^2=(z\bar z)^2$, $
 Q:=|\mathbf Q|=z\bar z$.

 In these variables the Poisson brackets and the Hamiltonian  read
\begin{equation}
 \{Q_k,Q_l\}=0,
 \qquad
 \{P_k,Q_l\}=\delta_{kl},
 \qquad
 \{P_k,P_l\}
 ={-\frac{\mathcal{J}_0+BR^2_0}{2}}\epsilon_{klm}\frac{Q_m}{Q^3},
\end{equation}
\begin{equation}
 \mathcal H_{\mathrm{Ros}}=
 \frac{1+Q}{R_0^2}
 \left[Q\mathbf P^2+(\mathbf Q\cdot\mathbf P)^2\right]
 +\frac{\bigl((1+Q)\mathcal{J}_0+BR_0^2\bigr)^2}{4R_0^2Q}+R_0^2(1+Q)
 \left(
 \omega_0^2
 +\frac{2\omega_1^2}{Q+Q_3}
 +\frac{2\omega_2^2}{Q-Q_3}
 \right)
 -R_0^2\sum_{a=0}^{2}\omega_a^2.
\end{equation}
To reduce the system to three dimensions, we fix the value of $\mathcal{J}_0$:
\begin{equation}
\mathcal{ J}_0=-2s-BR^2_0
\label{J0s}\end{equation}
We thus obtain a system with the Poisson brackets describing the motion of a particle in a Dirac monopole field,
\begin{equation}
 \{Q_k,Q_l\}=0,
 \qquad
 \{P_k,Q_l\}=\delta_{kl},
 \qquad
 \{P_k,P_l\}
 =s\epsilon_{klm}\frac{Q_m}{Q^3},
 \label{eq:reduced-monopole-brackets-Q}
\end{equation}
and with the Hamiltonian
\begin{equation}
 \mathcal H^{(B)}_{\mathrm{red}}=
 \frac{1+Q}{R^2_0}
 \left[Q\mathbf P^2+(\mathbf Q\cdot\mathbf P)^2\right]
 +\frac{(1+Q)^2}{4R^2_0Q}
 \left(2s+\frac{BQR^2_0}{1+Q}\right)^2
  +R^2_0(1+Q)
 \left(
 \omega_0^2
 +\frac{2\omega_1^2}{Q+Q_3}
 +\frac{2\omega_2^2}{Q-Q_3}
 \right)
 -R^2_0\sum_{a=0}^{2}\omega_a^2.
 \label{eq:hred-magnetic-Q}
\end{equation}
The second term in the Hamiltonian  expands as
\begin{equation}
 \frac{(1+Q)^2}{4R^2_0Q}
 \left(2s+\frac{BQR^2_0}{1+Q}\right)^2
 =\frac{s^2(1+Q)^2}{R^2_0Q}
 +Bs(1+Q)+\frac{B^2R^2_0Q}{4}.
\end{equation}
We next introduce conformally flat coordinates by the canonical  transformation
\begin{equation}
 \mathbf q=f(Q)\mathbf Q,
 \qquad
 \mathbf p=\frac{1}{f(Q)}\left(
 \mathbf P
 -\frac{f'(Q)}{f(Q)+Qf'(Q)}
 \frac{\mathbf Q\cdot\mathbf P}{Q}\mathbf Q
 \right),
 \label{eq:conformal-transformation}
\end{equation}
where
\begin{equation}
 f(Q)
 =\frac{1}{\bigl(\sqrt{1+Q}+1\bigr)^2},
\qquad
 f'(Q)
 =-\frac{1}{
 \sqrt{1+Q}\bigl(\sqrt{1+Q}+1\bigr)^3},\qquad {\rm with }\quad Q=|\mathbf Q|.
\end{equation}
The  inverse   transformation is
\begin{equation}
 \mathbf Q=\frac{4\mathbf q}{(1-q)^2},
 \qquad
 \mathbf P=\frac{(1-q)^2}{4}
 \left(
 \mathbf p
 -\frac{2(\mathbf p\cdot\mathbf q)}{q(1+q)}\mathbf q
 \right),\quad {\rm with}\quad q=|\mathbf q|.
 \label{eq:inverse-conformal-transformation}
\end{equation}
Consequently,
\begin{equation}
 \mathbf P^2
 =\frac{(1-q)^4}{16}
 \left[
 \mathbf p^2
 -\frac{4(\mathbf q\cdot\mathbf p)^2}{q(1+q)^2}
 \right],\quad
 \mathbf Q\cdot\mathbf P
 =\frac{1-q}{1+q}(\mathbf q\cdot\mathbf p),
 \quad
 Q=\frac{4q}{(1-q)^2},
 \qquad 0<q<1.
\end{equation}
The transformation preserves the structure of the Poisson brackets
\begin{equation}
 \{q_k,q_l\}=0,
 \qquad
 \{p_k,q_l\}=\delta_{kl},
 \qquad
 \{p_k,p_l\}
 =s\epsilon_{klm}\frac{q_m}{q^3},
 \label{eq:reduced-monopole-brackets-q}
\end{equation}
and transforms the reduced Hamiltonian into the following form:
\begin{equation}
 \begin{aligned}
 \mathcal H_{\mathrm{red}}&=
 \frac{q(1+q)^2}{4R^2_0}
 \left(
 \mathbf p^2+\frac{s^2}{q^2}
 +\frac{2R^4_0\omega_1^2}{q(q+q_3)}
 +\frac{2R^4_0\omega_2^2}{q(q-q_3)}
 \right)  +\left(\omega_0^2+\frac{Bs}{R^2_0}+\frac{B^2}{4}+\frac{s^2}{R^4_0}\right)
 \frac{4R^2_0q}{(1-q)^2}
 -R^2_0\left(
 \omega_1^2+\omega_2^2-\frac{s^2}{R^4_0}
 \right)+Bs.
 \end{aligned}
 \label{eq:hred-conformal-second}
\end{equation}

Let us now fix the constant-energy surface
\begin{equation}
 \mathcal H_{\mathrm{red}}=E_{\mathrm{osc}},
 \label{oes}
\end{equation}
and multiply the energy-shell equation by
$(1-q)^2/(2R^2_0q)$.

We then define
\begin{equation}
r_0=R_0^2,\qquad 
 \gamma
 =E_{\mathrm{osc}}-Bs+r_0(\omega_1^2+\omega_2^2)-\frac{s^2}{r_0},\qquad
%
 -\mathcal E
 =2\omega_0^2+\frac{s^2}{r_0^2}
 +\frac{E_{\mathrm{osc}}}{r_0}
 +\omega_1^2+\omega_2^2
 +\frac{Bs}{r_0}+\frac{B^2}{2}.
 \label{eq:magnetic-calE}
\end{equation}
In terms of these parameters, the constant-energy surface \eqref{oes} becomes equivalent to
\begin{equation}
 \mathcal H_{g\mathrm{MICZ}}=\mathcal E,
\end{equation}
where
\begin{equation}
 \mathcal H_{g\mathrm{MICZ}}=
 \frac{(1-q^2)^2}{8r_0^2}
 \left(
 \mathbf p^2+\frac{s^2}{q^2}
 +\frac{2r_0^2\omega_1^2}{q(q+q_3)}
 +\frac{2r_0^2\omega_2^2}{q(q-q_3)}
 \right)
 -\gamma\frac{1+q^2}{2r_0q}.
 \label{eq:gMICZ-Hamiltonian}
\end{equation}
{\sl Thus, we have transformed the energy surface of the $ \mathbb{CP}^2$-Rosochatius system into that of the generalized MICZ-Kepler system on a three-dimensional hyperboloid \cite{mnMICZ}.
}
 The monopole charge remains $s$, whereas the original
magnetic field changes the Coulomb coupling $\gamma$ and the energy
$\mathcal E$.
\subsection*{Constants of motion}
Let us reduce the constants of motion \eqref{Rcm2} to those of the generalized MICZ-Kepler system on the hyperboloid.
%
We first introduce
\begin{equation}
 L_k
  =-\frac{1}{2}\sum_{a,b=1}^{2}(\sigma_k)_{ba}J_{a\bar b}\\
 =\epsilon_{klm}p_lq_m
  +\frac{\mathcal J_0+BR_0^2}{2}\frac{q_k}{q},
 \qquad k=1,2,3.
 \label{eq:angular-momentum-before-level}
\end{equation}
On the level surface \eqref{J0s}, these functions become the components of the monopole angular momentum:
\begin{equation}
 L_k
 =\epsilon_{klm}p_lq_m-s\frac{q_k}{q},\;\qquad \{L_k,L_l\}=\epsilon_{klm}L_m.
 \label{eq:monopole-angular-momentum}
\end{equation}
In terms of these functions, the first two reduced integrals in \eqref{Rcm2} read
\begin{equation}
 \mathcal L=L_3\qquad  \mathcal K
 =L_1^2+L_2^2+L_3^2
 +2r_0^2q\left(\frac{\omega_1^2}{q+q_3}+\frac{\omega_2^2}{q-q_3}\right),
 \label{Lred}\ee
while the last integral, restricted to the energy surface \eqref{oes}, takes the form
 \be
  \begin{aligned}
  \mathcal A
  &=\left(\frac{1+q^2}{2r_0}p_1-\frac{\mathbf q\cdot\mathbf p}{r_0}q_1\right)L_2
     -\left(\frac{1+q^2}{2r_0}p_2-\frac{\mathbf q\cdot\mathbf p}{r_0}q_2\right)L_1  +\gamma\frac{q_3}{q}
     +\frac{1+q^2}{2r_0q}\left(
        \frac{r^2_0\omega_1^2(q-q_3)}{q+q_3}
        -\frac{r^2_0\omega_2^2(q+q_3)}{q-q_3}
      \right) \\
  &=T_1L_2-T_2L_1+\gamma\frac{q_3}{q}
     +\frac{1+q^2}{2r_0q}\left(
        \frac{r^2_0\omega_1^2(q-q_3)}{q+q_3}
        -\frac{r^2_0\omega_2^2(q+q_3)}{q-q_3}
      \right),
  \end{aligned}
 \label{eq:J-osc-reduced}
\end{equation}
where we have introduced the hyperbolic translation generators
\begin{equation}
 T_k
 =\frac{1+q^2}{2r_0}p_k
 -\frac{\mathbf q\cdot\mathbf p}{r_0}q_k.
 \label{eq:hyperbolic-translations}
\end{equation}
Thus, $\mathcal A$ corresponds to a deformation of the third component of the Runge-Lenz vector.

The reduced constants of motion obey the relations
\begin{equation}
 \{\mathcal H_{g\mathrm{MICZ}},\mathcal A\}
 =\{\mathcal H_{g\mathrm{MICZ}},\mathcal K\}
 =\{\mathcal H_{g\mathrm{MICZ}},\mathcal L\}=0,\qquad \{\mathcal L,\mathcal A\}
 =\{\mathcal L,\mathcal K\}=0,\quad \{\mathcal A,\mathcal K\}=S,
\end{equation}
 where
 \begin{equation}
 \begin{split}
 S^2={}&
 \left(2\mathcal H_{g\mathrm{MICZ}}+\frac{\mathcal K}{r_0^2}\right)
 \left[4\left(\mathcal K-\frac{F_++F_-}{4}\right)^2-F_+F_-\right]-4\mathcal K(\mathcal A^2-\gamma^2)
 -2\gamma\left[F_+(\mathcal A+\gamma)-F_-(\mathcal A-\gamma)\right],
 \label{eq:nonlinear-closure}
 \end{split}
\end{equation}
and
\begin{equation}
 F_+=4r_0^2\omega_2^2+(\mathcal L+s)^2,
 \qquad
 F_-=4r_0^2\omega_1^2+(\mathcal L-s)^2.
\label{Fpm}\end{equation}

Equivalently, \(S^2\) can be written as the determinant of a \(3\times3\) matrix,
\[
S^2=\det\begin{pmatrix}
 -2\mathcal H_{g\mathrm{MICZ}}-\dfrac{\mathcal K}{r_0^2}
    & \mathcal A-\gamma & \mathcal A+\gamma \\[4pt]
 \mathcal A-\gamma & F_+ & \dfrac{F_++F_-}{2}-2\mathcal K \\[4pt]
 \mathcal A+\gamma & \dfrac{F_++F_-}{2}-2\mathcal K & F_-
\end{pmatrix}.
\]
The magnetic field enters this algebra through the shifted Coulomb coupling
$\gamma$ in \eqref{eq:magnetic-calE}; the monopole parameter remains
$s$.  In the limit $B\to0$, one recovers
\begin{equation}
 \gamma\longrightarrow
 E_{\mathrm{osc}}+r_0(\omega_1^2+\omega_2^2)-\frac{s^2}{r_0},
\qquad
 -\mathcal E\longrightarrow
 2\omega_0^2+\frac{s^2}{r_0^2}
 +\frac{E_{\mathrm{osc}}}{r_0}
 +\omega_1^2+\omega_2^2.
\end{equation}
Thus, we have constructed the complete set of symmetry generators of the generalized MICZ-Kepler system on the hyperboloid and obtained their algebra.
 \section{The generalized MICZ-Kepler problem on the sphere}
In the previous section, we constructed the generalized MICZ-Kepler problem on the hyperboloid and obtained its symmetry algebra.
By performing an appropriate analytic continuation, we can obtain its spherical counterpart.
First, let us rescale the phase-space variables of the generalized MICZ-Kepler system on the hyperboloid:
 \be
 \left(\mathbf{p}, \mathbf{q}\right)\; \to\;  \left(2r_0\mathbf{p},\frac{ \mathbf{q}}{2r_0}\right).
 \ee
This rescaling preserves the Poisson bracket relations \eqref{eq:reduced-monopole-brackets-q} but transforms the Hamiltonian \eqref{eq:gMICZ-Hamiltonian} into the form
 \begin{equation}
 \mathcal H_{g\mathrm{MICZ}}=
 \frac12\left(1-\frac{q^2}{4r^2_0}\right)^2
 \left(
 \mathbf p^2+\frac{s^2}{q^2}
 +\frac{2r_0^2\omega_1^2}{q(q+q_3)}
 +\frac{2r_0^2\omega_2^2}{q(q-q_3)}
 \right)
 -\left(1+\frac{q^2}{4r^2_0}\right)\frac{\gamma}{q}.
 \label{gMICZ-rescale}
\end{equation}
We then perform the analytic continuation in the curvature parameter, keeping $r_0^2\omega_a^2$ fixed for $a=1,2$.
 \be
 r_0\to \imath r_0, \qquad \omega_{1,2}\to -\imath   \omega_{1,2}
 \label{rot}\ee
Under this analytic continuation, the Hamiltonian \eqref{gMICZ-rescale} becomes the Hamiltonian of the generalized MICZ-Kepler system on a three-dimensional sphere:
  \be
 \mathcal H_{g\mathrm{MICZ}}=
 \frac12\left(1+\frac{q^2}{4r^2_0}\right)^2
 \left(
 \mathbf p^2+\frac{s^2}{q^2}
 +\frac{2r_0^2\omega_1^2}{q(q+q_3)}
 +\frac{2r_0^2\omega_2^2}{q(q-q_3)}
 \right)
 -\left(1-\frac{q^2}{4r^2_0}\right)\frac{\gamma}{q}.
 \label{gMICZsphere}.
 \ee
  The analytic continuation \eqref{rot} does not change the integrals \eqref{Lred}: $\mathcal L\; \to\;\mathcal L_{\mathrm{sph}}= {\mathcal L}$, $\mathcal K\;\to\;
 \mathcal K_{\mathrm{sph}}=\mathcal K\;$, 
 \be
 \mathcal L_{\mathrm{sph}} = L_3,\qquad
 \mathcal K_{\mathrm{sph}} =L_1^2+L_2^2+L_3^2
   +2r_0^2q\left(\frac{\omega_1^2}{q+q_3}+\frac{\omega_2^2}{q-q_3}\right),
 \ee
  and maps
 $\mathcal A$ to $\mathcal A_{\mathrm{sph}}$, where
 \begin{equation}
 \mathcal A_{\mathrm{sph}} =
   T_{\mathrm{sph},1}L_2-T_{\mathrm{sph},2}L_1+\gamma\frac{q_3}{q}
   +\frac{1-q^2/(4r_0^2)}{q}
    \left(
     r_0^2\omega_1^2\frac{q-q_3}{q+q_3}
     -r_0^2\omega_2^2\frac{q+q_3}{q-q_3}
    \right).
 \label{eq:spherical-integrals}
 \end{equation}
 Here $L_k$ is the monopole angular momentum
 \eqref{eq:monopole-angular-momentum} in the rescaled variables, and $T_{\mathrm{sph},k}$ is 
 the spherical translation generator 
 \begin{equation}
 T_{\mathrm{sph},k}
 =\left(1-\frac{q^2}{4r_0^2}\right)p_k
   +\frac{\mathbf q\cdot\mathbf p}{2r_0^2}q_k.
 \end{equation}
These functions are integrals of the generalized MICZ-Kepler problem on the sphere.
%
Their symmetry algebra is given by
 \begin{equation}
 \{\mathcal L,\mathcal A_{\mathrm{sph}}\}
 =\{\mathcal L,{\mathcal K}\}=0,
 \qquad
 \{\mathcal A_{\mathrm{sph}},\mathcal K \}
 =S_{\mathrm{sph}}.
 \end{equation}
This continuation transforms the relation \eqref{eq:nonlinear-closure} into its spherical counterpart:
 \begin{equation}
 S_{\mathrm{sph}}^2={}
 \left(2\mathcal H_{g\mathrm{MICZ}}-\frac{\mathcal K }{r_0^2}\right)
 \left[
  4\left(\mathcal K-\frac{F_{+}+F_{-}}{4}\right)^2
  -F_{+}F_{-}
 \right]-4\mathcal K(\mathcal A_{\mathrm{sph}}^2-\gamma^2)
 -2\gamma\left[F_{+}(\mathcal A_{\mathrm{sph}}+\gamma)
               -F_{-}(\mathcal A_{\mathrm{sph}}-\gamma)\right],
 \label{eq:spherical-closure}
 \end{equation}
 where $F_\pm$ are defined by \eqref{Fpm}.

Equivalently, \(S_{\mathrm{sph}}^2\) can be written as the determinant of a \(3\times3\) matrix,
\[
S_{\mathrm{sph}}^2=\det\begin{pmatrix}
 -2\mathcal H_{g\mathrm{MICZ}}+\dfrac{\mathcal K}{r_0^2}
    & \mathcal A_{\mathrm{sph}}-\gamma & \mathcal A_{\mathrm{sph}}+\gamma \\[4pt]
 \mathcal A_{\mathrm{sph}}-\gamma & F_{+} & \dfrac{F_{+}+F_{-}}{2}-2\mathcal K \\[4pt]
 \mathcal A_{\mathrm{sph}}+\gamma & \dfrac{F_{+}+F_{-}}{2}-2\mathcal K & F_{-}
\end{pmatrix}.
\]
Thus, we have obtained the classical counterpart of the quantum generalized MICZ-Kepler problem on the sphere \cite{mnMICZ} and determined the algebra of its constants of motion.
\section{Discussion and outlook}
In this paper, we have performed the Kustaanheimo-Stiefel transformation of the $\mathbb{CP}^2$-Rosochatius system and shown that it yields the generalized MICZ-Kepler system on a three-dimensional hyperboloid. We have also reduced the constants of motion of the $\mathbb{CP}^2$-Rosochatius system to those of the generalized MICZ-Kepler system and obtained their symmetry algebra. By performing an analytic continuation, we have derived the corresponding system on a three-dimensional sphere, together with its constants of motion and symmetry algebra.

An important feature of this construction is that the hidden symmetries of the resulting three-dimensional systems are inherited from those of the initial four-dimensional system. In particular, the nonlinear algebra of the reduced integrals can be obtained from the symmetry algebra of the $\mathbb{CP}^2$-Rosochatius system rather than by a direct calculation of the Poisson brackets in three dimensions. The close similarity between the symmetry algebras of the flat, hyperbolic, and spherical systems illustrates the usefulness of this approach.The constant magnetic field of the initial system does not introduce an independent magnetic-field parameter into the final Coulomb-like system. Its effect is absorbed into the redefinition of the parameters, whereas the magnetic interaction in three dimensions is described by the Dirac monopole field. 

The quantum generalized MICZ-Kepler systems on the sphere and hyperboloid have already been studied in Ref.~\cite{mnMICZ}. A natural next step would be to construct the quantum counterparts of the symmetry generators obtained here and to determine their algebra, including possible ordering corrections. In particular, it would be interesting to compare the results of quantizing the reduced system with those of reducing the quantum $\mathbb{CP}^2$-Rosochatius system and to establish the correspondence betwee n their symmetry algebras.

The present construction also suggests a way of obtaining integrable deformations of the generalized MICZ-Kepler systems. Namely, starting from integrable deformations of the $\mathbb{CP}^2$-Rosochatius system that preserve the $U(1)$ symmetry and admit a sufficient number of invariant integrals, one may obtain integrable Coulomb-like systems on the hyperboloid and, where an appropriate analytic continuation is possible, on the sphere. 

Finally, an open question is the construction of a superintegrable $\mathbb{CP}^N$ counterpart of the Calogero model. The existence of the $\mathbb{CP}^N$-Rosochatius system and of the spherical Calogero models suggests that such a generalization may be possible. If a suitable complex-projective Calogero system can be constructed, one may ask whether a reduction analogous to that considered here yields superintegrable Calogero-Coulomb-like systems with monopole interactions.

\acknowledgments

 The   work of E. Kh. and H. Sh. was partially supported  
by the 
Higher Education and Science Committee of  Armenia, under the Remote Laboratory Program, project  24RL-1C047 .

\end{document}